\documentclass[11pt]{article}
\usepackage[a4paper,margin=27mm]{geometry}
\usepackage[T1]{fontenc}
\usepackage{lmodern,microtype,amsmath,amssymb,amsthm,booktabs}
\usepackage[font=small,labelfont=bf]{caption}

\usepackage[nocompress]{cite}

\usepackage[hidelinks]{hyperref}
\usepackage{enumitem}
\usepackage{placeins}
\newtheorem{theorem}{Theorem}[section]
\newtheorem{lemma}[theorem]{Lemma}
\newtheorem{proposition}[theorem]{Proposition}
\newtheorem{corollary}[theorem]{Corollary}
\newtheorem{conjecture}[theorem]{Conjecture}
\theoremstyle{remark}\newtheorem{remark}[theorem]{Remark}
\newcommand{\Z}{\mathbb Z}
\newcommand{\C}{\mathbb C}
\newcommand{\Q}{\mathbb Q}

\newcommand{\papertitle}{On the Maximum Size of Perfect Sequence Families with Optimal Crosscorrelation}
\title{\papertitle}
\author{
Gaofei Wu
\thanks{G. Wu and Z. Wang are with the State Key Laboratory of Integrated Service Networks, School of Cryptology, Xidian University, Xi'an, 710071, China.
Email: gfwu@xidian.edu.cn, zlwang@xidian.edu.cn. }
, Zilong Wang, 
Zhengbang Zha
\thanks{Z. Zha is with the College of Mathematics and System Sciences, Xinjiang University, Urumqi 830046, China.
Email: zhazhengbang@163.com.}
}
\date{}
\hypersetup{pdftitle={\papertitle},
  pdfsubject={Cardinality bounds for Sarwate-optimal families of perfect sequences},
  pdfkeywords={perfect sequences, Sarwate bound, circular Florentine arrays, field descent}}
\begin{document}\maketitle

\begin{abstract}
The Sarwate bound states that the maximum periodic crosscorrelation
magnitude between two unimodular perfect sequences of length $L$
is at least $\sqrt L$. Let $A(L)$ denote the largest size of a family
of such sequences whose pairwise periodic crosscorrelations have
magnitude $\sqrt L$ at every shift. In 2022, Wang et al.\ formulated
this cardinality problem and proved the general upper bound
$A(L)\le L$. We sharpen this bound to $A(L)\le L-1$ by adjoining
the standard and Fourier bases to the circulant bases generated by
the sequences. When the entries are restricted to $q$th roots of
unity, we denote the corresponding maximum by $A(q,L)$.
For every prime $p$ and positive integers $m$ and $s$ with
$\gcd(p,m)=1$, we prove $A(mp^s,p^{2s})\le p^s-1$ using cyclotomic
field descent. 
We also develop an orbit-based construction of
circular Florentine arrays of prime-square order.
Using this construction, we obtain a seven-row
circular Florentine array of order  $7^2$, improving the previously reported lower bound
on the maximum number of rows from 6 to 7. From this array, 
we construct seven $7^2$-phase perfect sequences of length $7^4$
whose pairwise periodic crosscorrelations attain the Sarwate bound.
Consequently, $A(7^2,7^4)\ge7$, and a lifting argument gives
$A(7^{2t},7^{4t})\ge7$ for every $t\ge1$. Finally,  we propose two conjectures
concerning larger phase alphabets and circular Florentine arrays
of prime-power order.
\end{abstract}


\section{Introduction}

Perfect sequences have zero periodic autocorrelation at every
nonzero shift and are widely used in communication and radar systems \cite{golombbook}.
% In a periodic spreading system, the
% interference between two users depends on the crosscorrelation
% of their spreading sequences. Let be two such
% sequences of length $L$ with unit-modulus entries. For an
% integer delay of $\tau$ chips, a filter matched to $f/\sqrt L$
% has output magnitude $|C_{f,g}(\tau)|/L$ when the input is
% $g(\cdot+\tau)/\sqrt L$. Here $C_{f,g} denotes the periodic
% crosscorrelation.
For two distinct  unimodular perfect sequences $f$ and $g$ of length $L$, Sarwate's
inequality \cite{sarwate} gives
$\max_\tau |C_{f,g}(\tau)|\ge\sqrt L$, where $C_{f,g}(\tau)$ denotes the periodic
 crosscorrelation of $f$ and $g$ at time shift $\tau$. We call a family of such
sequences \emph{Sarwate optimal} if every pair of distinct members
attains this bound.
The number of sequences in such a family is not constrained by the Sarwate inequality, since its family-size term vanishes when the out-of-phase autocorrelations are zero.

Let $A(L)$ denote the maximum size of a Sarwate-optimal family of
unimodular perfect sequences of length $L$, and let $A(q,L)$ denote
the corresponding maximum when the entries are restricted to
$q$-th roots of unity. In 2022, Wang, Chen, and Gong \cite{wang}
studied this cardinality problem and proved the general upper
bound $A(L)\le L$.

Classical constructions of perfect polyphase sequences include the Frank and Chu sequences \cite{frank,chu}, the Milewski sequences \cite{milewski}, generalized chirp-like sequences \cite{popovic}, and constructions obtained from generalized bent functions \cite{chungkumar}. Mow \cite{mow1995,mow1996} gave a unified construction that includes all the above families as special cases. These constructions establish the existence of perfect sequences for many combinations of length and phase alphabet.
 Sarwate-optimal families have been
obtained from decimations of Frank--Heimiller sequences
\cite{alltop1984,mow1995decimation}, modulatable orthogonal
sequences \cite{suehiro}, and generalized chirp-like sequences
\cite{popovic}.

For every odd prime $p$, the Chu construction \cite{chu,popovic}
gives a Sarwate-optimal family of $p-1$ $p$-phase sequences of
length $p$. Using Fermat quotients, Park et al.~\cite{park}
constructed families of the same size over the same alphabet at
length $p^2$. 
For every odd $N>1$, Song and Song \cite{song2018} constructed
$N$-phase Sarwate-optimal families of length $N^2$ with $\ell-1$
members, where $\ell$ is the smallest prime divisor of $N$.
Later, Song and Song \cite{song2021},  and
Zhang and Helleseth \cite{zhang2022} used 
circular Florentine arrays (CFAs) to construct
Sarwate-optimal families of size greater than
$\ell-1$ for several composite values of $N$. 
% It was shown that 
% a CFA of order $N$ with $k$ rows
% yields a Sarwate-optimal family of $k$ $N$-phase
% perfect sequences of length $N^2$
% \cite{song2021,zhang2022}.
Let $F_c(N)$ denote the maximum number of rows
in a CFA of order $N$.
These constructions yield
$
 F_c(N)\leq A(N,N^2).
$
Moreover, Song and Song
\cite{song2021} showed that
$F_c(N)$ is the maximum family size within their
generalized Milewski construction with constituents
of length one.
% These inequalities alone do not show whether either family has
% maximum size for its length and alphabet.
In addition,   for an odd prime $p$, Hiranandani and Schlenker
\cite{hiranandani} showed that every $p$-phase perfect sequence
of length $p$ is a quadratic-phase sequence up to a constant
phase factor. Leung, Chue, and Zhao \cite{leung2025} extended
this result to $q$-phase perfect sequences for every $q$
divisible by $p$. These classification results, together with
the Chu construction \cite{chu}, yield $A(q,p)=p-1$ whenever
$p\mid q$.
% However, these results do not establish whether the same
% upper bound holds without the restriction on the phase
% alphabet.

% Let $F_c(N)$ denote the maximum number of rows in
% a CFA of order $N$. Song and Song \cite[Thm.~4]{song2021} showed
% that $F_c(N)$ is the maximum family size within their generalized
% Milewski construction with constituents of length one.

For every prime $p$ and every $q$ divisible by $p$,
Leung, Schmidt, and Zhao \cite{lsz} showed that
every $q$-phase perfect sequence of length $p^2$ has the form
\[
 g(j+pt)=u_j\zeta_p^{t\pi(j)},\qquad 0\le j,t<p,
\]
where  $u_j$ is a $q$th root of unity, $\zeta_p=\exp(2\pi i/p)$,  and $\pi$ is a
permutation of $\mathbb Z_p$. 
Sequences of this form are precisely the generalized
Milewski sequences with constituents of length one.
By the crosscorrelation criterion of Song and
Song~\cite{song2021}, a family of such
sequences is Sarwate-optimal if and only if the
corresponding permutations form a CFA.
Since $F_c(p)=p-1$~\cite{song2000}, it follows that
$A(q,p^2)=p-1$, where  $p\mid q$.

These results determine the maximum family size
at lengths $p$ and $p^2$ for the phase alphabets
considered above.
Nevertheless, several questions remain to be addressed.
First, can the general upper bound $A(L)\leq L$
of Wang et al.~\cite{wang} be improved without
restricting the phase alphabet?
Second, let $P=p^s$ with $s\geq2$.
Within the generalized Milewski construction
with constituents of length one, the maximum
family size is $F_c(P)\leq P-1$.
Does the upper bound $P-1$ also hold for
arbitrary Sarwate-optimal families of $q$-phase
perfect sequences of length $P^2$?
Third, the classical linear construction gives
$F_c(p^2)\geq p-1$ for every prime $p$.
For which primes can this lower bound be improved?
Motivated by these questions, we investigate how the
sequence length and phase alphabet constrain the maximum
size of a Sarwate-optimal family of perfect sequences.
Our main contributions are as follows.

\begin{enumerate}[label=\arabic*),leftmargin=*]
\item Using the connection between unimodular perfect
sequences and mutually unbiased bases, we sharpen the
general upper bound of Wang et al.~\cite{wang} from
$A(L)\leq L$ to $A(L)\leq L-1$ for every $L\geq2$.
Consequently, we determine the exact value
$A(p)=p-1$ for every prime $p$, without any restriction
on the phase alphabet.

\item  For every prime $p$ and all positive integers $s$ and $m$, we show 
$$
 A(mp^s,p^{2s})\le p^s-1, 
$$
where  $\gcd(p,m)=1$.
For $s\ge2$, this reduces the general upper bound from $p^{2s}-1$
to $p^s-1$.
% We use cyclotomic field descent to associate an injective
% column position map on $\Z_{p^s}^\times$ with each sequence.
% By applying a Fourier coordinate comparison to the
% normalized crosscorrelation, we prove that the difference
% of any two such maps is also injective. These two
% properties suffice to bound the family size without
% classifying all perfect sequences of length $P^2$.
% without requiring a classification of perfect sequences
% at length $p^{2s}$.
% For $P=p^s>2$, we combine cyclotomic field
% descent with Fourier analysis of the $P$ columns of each sequence
% to obtain an injective map from $\Z_P^\times$ to $\Z_P$.
% We show that the difference of any two such maps is also
% injective when the corresponding sequences attain the Sarwate bound.

\item We construct a seven-row CFA of order $7^2$, raising the
lower bound on $F_c(7^2)$ reported by Song \cite[Table~1]{song2000}
and Ye et al.~\cite[Table~I]{ye2023} from 6 to 7. Together
with our new bound $A(7^2,7^4)\le 7^2-1 $, this gives
$
 7\le F_c(7^2)\le A(7^2,7^4)\le 48.
$
% Digit lifting yields $F_c(7^{2t})\ge7$ and
% $A(7^{2t},7^{4t})\ge7$ for every $t\ge1$.
\end{enumerate}

The remainder of this paper is organized as follows.
Section~\ref{sec:preliminaries} reviews several correlation identities and the basic properties of circular Florentine arrays and mutually unbiased bases.
Section~\ref{sec:bounds} 
establishes upper bounds on the cardinality of Sarwate-optimal families of perfect polyphase sequences.
Section~\ref{sec:cyclic} 
presents an explicit construction of a seven-row circular
Florentine array of order $7^2$.            Section~\ref{sec:conclusion}
concludes the paper. 

\section{Preliminaries}\label{sec:preliminaries}

% We recall the correlation identities and the circular Florentine
% array criterion for Sarwate optimality. We then state the results
% on mutually unbiased bases and cyclotomic fields used in
% Section~\ref{sec:bounds}.

\subsection{Perfect Sequences and Periodic Correlation}

For $n\ge1$, let $\zeta_n=\exp(2\pi i/n)$ and $\mu_n=\{\zeta_n^a:a\in\Z\}$. For $L\ge2$, let $f=(f(0),f(1),\cdots, f(L-1) )$ and   $g=(g(0),g(1),\cdots, g(L-1) )$ be two complex-valued sequences of length $L$.   Define the cross-correlation of $f$  and $g$ at shift $\tau$ as 
\begin{equation}\label{eq:correlation}
 C_{f,g}(\tau)=\sum_{n\in\Z_L}\overline{f(n)}g(n+\tau).
\end{equation}
Here $\overline a$ denotes the complex conjugate of $a$. 
A sequence $f$ is \emph{unimodular} if $|f(n)|=1$ for every $n$, and \emph{perfect} if $C_{f,f}(\tau)=L\delta_{\tau,0}$, where $\delta$ is the Kronecker delta function. A \emph{$q$-phase} sequence has all its entries in $\mu_q$.

Let $\mathcal S$ be a family of $M\ge2$ unimodular sequences of length
$L$. Define
\[
 \theta_a=\max_{g\in\mathcal S}\max_{\tau\ne0}|C_{g,g}(\tau)|
 \]
 and \[\theta_c=\max_{\substack{f,g\in\mathcal S\\f\ne g}}
             \max_{\tau}|C_{f,g}(\tau)|.
\]
The Sarwate bound \cite{sarwate} shows  that
\begin{equation}\label{eq:sarwate}
 \frac{\theta_c^2}{L}
 +\frac{L-1}{L(M-1)}\frac{\theta_a^2}{L}\ge1.
\end{equation}
If every member of $\mathcal S$ is perfect, then $\theta_a=0$, and
\eqref{eq:sarwate} reduces to
$
 \theta_c\ge\sqrt L.
$
The term containing $M$ vanishes when $\theta_a=0$, so \eqref{eq:sarwate} gives no upper bound on the family size.

For distinct perfect sequences $f$ and $g$, define
$\theta(f,g)=\max_\tau |C_{f,g}(\tau)|$. A
\emph{Sarwate-optimal perfect family} is a family of unimodular perfect
sequences for which $\theta(f,g)=\sqrt L$ for every distinct pair.
 Let $A(L)$ be  the maximum possible size of a Sarwate-optimal perfect family, and $A(q,L)$ be the corresponding maximum under
the alphabet restriction $\mu_q$. 
It is easy to see that if $ q\mid q'$, then 
\begin{equation}\label{eq:alphabet}
 A(q,L)\le A(q',L)\le A(L).
\end{equation}

% Denote the Hermitian inner product by $\langle x,y\rangle=\sum_n\overline{x(n)}y(n)$.
Let $f=(f(0),f(1),\ldots,f(L-1))$ be a complex-valued
sequence of length $L$. The discrete Fourier transform
(DFT) of $f$ is defined by
\begin{equation}\label{eq:fourier-toolkit}
\widehat f(k)=\sum_{n=0}^{L-1}f(n)\zeta_L^{kn}.
\end{equation}
It is well known that 
\[
 f(n)=\frac1L\sum_{k=0}^{L-1}\widehat f(k)\zeta_L^{-kn},
 \] and
 \begin{equation}\label{pasavel}
     \sum_{k=0}^{L-1}|\widehat f(k)|^2
 =L\sum_{n=0}^{L-1}|f(n)|^2.
 \end{equation}
 % We use the standard character-orthogonality identity
% \begin{equation}\label{eq:character-sum}
%  \sum_{n=0}^{N-1}\zeta_N^{an}
%  =\begin{cases}N,&a\equiv0\pmod N,\\0,&a\not\equiv0\pmod N.\end{cases}
% \end{equation}
The following lemma gives an elementary identity
for complex numbers of unit modulus.
\begin{lemma}\label{lem:unit-sum}
If $|z_t|=1$ for $0\le t<L$, then
\begin{equation}\label{eq:unit-sum-equality}
 L^2-\left|\sum_{t=0}^{L-1}z_t\right|^2
 =\sum_{0\le t<u<L}|z_t-z_u|^2.
\end{equation}
Consequently, $\left|\sum_{t=0}^{L-1}z_t\right|=L$ if and only if
$z_0=\cdots=z_{L-1}$.
\end{lemma}
\begin{proof}
Expanding the square and pairing conjugate terms gives
\[
 \left|\sum_{t=0}^{L-1} z_t\right|^2=L+2\sum_{0\le t<u<L}\Re(z_t\overline{z_u}).
\]
Summing $|z_t-z_u|^2=2-2\Re(z_t\overline{z_u})$ over the
$\binom L2$ pairs gives the claimed identity. The sum of the
squared distances vanishes if and only if all $z_t$ are equal.
\end{proof}
The following lemma is well known. For completeness, we provide a proof here.
\begin{lemma}\label{lem:flat}
 Let $f=(f(0),f(1),\cdots, f(L-1) )$ and   $g=(g(0),g(1),\cdots, g(L-1) )$ be two complex-valued sequences of length $L$. Then  
\begin{equation}\label{eq:cross-spectrum}
 \widehat{C_{f,g}}(k)=\overline{\widehat f(k)}\,\widehat g(k).
\end{equation}
A unimodular sequence $g$ is perfect if and only if
$|\widehat g(k)|=\sqrt L$ for all $k\in\Z_L$.
If $f$ and $g$ are perfect, then
\begin{equation}\label{eq:cross-energy}
 \sum_{\tau\in\Z_L}|C_{f,g}(\tau)|^2=L^2.
\end{equation}
In particular, the pair attains the Sarwate bound if and only if
$|C_{f,g}(\tau)|=\sqrt L$ at every shift.
\end{lemma}
\begin{proof}
  Note that  $\zeta_L^{k\tau}=\zeta_L^{-kn}\zeta_L^{ku}$, where $u=n+\tau$. Hence
\begin{align*}
 \widehat{C_{f,g}}(k)
 &=\sum_{n\in\Z_L}\overline{f(n)}
          \sum_{\tau\in\Z_L}g(n+\tau)\zeta_L^{k\tau}\\
 &=\left(\sum_{n\in\Z_L}\overline{f(n)}\zeta_L^{-kn}\right)
   \left(\sum_{u\in\Z_L}g(u)\zeta_L^{ku}\right)
 =\overline{\widehat f(k)}\,\widehat g(k).
\end{align*}
If $g$ is perfect, then $C_{g,g}(\tau)=0$ for $\tau \ne 0$. This is equivalent to   $\widehat{C_{g,g}}(k)=L$ for any $k$. Therefore,   $g$ is perfect if and only if $\widehat{C_{g,g}}(k)=|\widehat g(k)|^2=L$ for every $k$. 

If both $f$ and $g$ are perfect, by \eqref{pasavel} and
\eqref{eq:cross-spectrum}, 
\[
 \sum_{\tau\in\Z_L}|C_{f,g}(\tau)|^2
 =\frac1L\sum_{k\in\Z_L}|\widehat f(k)|^2|\widehat g(k)|^2
 =\frac1L\sum_{k\in\Z_L}L^2=L^2.
\]
The values $|C_{f,g}(\tau)|^2$ have average $L$. Their maximum
is $L$ if and only if $|C_{f,g}(\tau)|=\sqrt L$ at every shift.
\end{proof}

A circulant matrix $H$ with entries $H_{r,c}=g(c-r)\in\mu_q$
satisfies $(HH^*)_{r,s}=C_{g,g}(s-r)$, where $H^*$ denotes the
conjugate transpose. Thus $g$ is perfect precisely when $H$ is a
Butson Hadamard matrix, i.e., $HH^*=LI_L$ \cite{butson}.
For prime-power lengths this equivalence gives the following
existence criterion. Here $v_p(q)$ denotes the exponent of $p$ in $q$.

\begin{proposition} {\cite{duc}}\label{prop:existence}
Let $p$ be a prime and  $q,r$  be two positive integers. Then 
\[
 A(q,p^r)>0 \quad\Longleftrightarrow\quad
 v_p(q)\ge\lceil r/2\rceil
 \quad\textup{and}\quad (p^r,v_2(q))\ne(2,1).
\]
\end{proposition}
% In particular, if $r=2s$ with $s\ge1$, the length is at least four,
% so the exceptional case cannot occur. Hence
% \begin{equation}\label{eq:square-existence}
%  A(q,p^{2s})>0\quad\Longleftrightarrow\quad p^s\mid q.
% \end{equation}

\subsection{Circular Florentine Arrays}

A $k\times N$ \emph{circular Florentine array} (CFA) has permutation rows $\pi_i:\Z_N\to\Z_N$ such that an ordered pair of distinct symbols cannot occur at the same nonzero circular distance in two different rows. Let $F_c(N)$ denote the maximum number of rows in
 a CFA of order $N$.  
Write
$\pi_i(j)$ for the symbol in position $j$ of row $i$, and
$\rho_i(x)=\pi_i^{-1}(x)$ for the position of symbol $x$.

\begin{lemma}\cite{taylor,song2000,song2021}\label{lem:position}
The rows $\pi_i$ form a CFA if and only if $\rho_h-\rho_i$ is a
permutation of $\Z_N$ for each $i\ne h$. Equivalently, for each
$i\ne h$ and each $\delta\in\Z_N$,
\begin{equation}\label{eq:cfa-coincidence}
 \#\{j\in\Z_N:\pi_i(j)=\pi_h(j+\delta)\}=1.
\end{equation}
\end{lemma}
% \begin{proof}
% The distances from $x$ to $y$ in rows $i$ and $h$ agree precisely
% when $(\rho_h-\rho_i)(x)=(\rho_h-\rho_i)(y)$. Thus the CFA
% condition is equivalent to injectivity, hence bijectivity, of
% $\rho_h-\rho_i$. Moreover, a coincidence with common symbol $x$
% occurs at $j=\rho_i(x)$ exactly when $\rho_h(x)=j+\delta$.
% The left-hand side of \eqref{eq:cfa-coincidence} therefore counts
% the preimages of $\delta$ under $\rho_h-\rho_i$.
% \end{proof}

\begin{proposition}\cite{song2000}\cite{golomb}\label{prop:fc}
If $\ell$ is the smallest prime divisor of $N\ge2$, then
$\ell-1\le F_c(N)\le N-1.$ In particular, $F_c(p)=p-1$ for every
prime $p$, and $F_c(N)=1$ for even $N$.
\end{proposition}

% The lower bound follows by taking $\rho_a(x)=ax$ for
% $1\le a<\ell$: the multipliers and their nonzero differences are
% units modulo $N$.

The next lemma is
% the length-one constituent case of 
the generalized
Milewski construction given by  Song and Song
\cite{song2021}.
% With each constituent equal to $(1)$, their column multipliers are
% the phases $u_{i,j}$ below. The constituent correlation condition is
% then automatic, and their remaining condition is exactly
% \eqref{eq:cfa-coincidence}.

\begin{lemma}{\cite{song2021}}\label{lem:columnfamily}
Let $\pi_i$ be permutations of $\Z_N$ and let $|u_{i,j}|=1$.
The length-$N^2$ sequences
\begin{equation}\label{eq:columnfamily}
 g_i(j+Nt)=u_{i,j}\zeta_N^{t\pi_i(j)},\qquad 0\le j,t<N,
\end{equation}
are perfect. They satisfy $|C_{g_i,g_h}(\tau)|=N$ for every
$i\ne h$ and $\tau\in\Z_{N^2}$ if and only if the rows $\pi_i$
form a CFA.
\end{lemma}

% Within the class \eqref{eq:columnfamily}, the maximum family size
% is therefore $F_c(N)$ \cite[Thm.~4, part~1]{song2021}. 
Setting  
$u_{i,j}=1$ in Lemma \ref{lem:columnfamily} gives  \begin{equation}\label{eq:array-lower}
 F_c(N)\le A(N,N^2).
\end{equation}
% The right-hand side allows arbitrary $N$-phase perfect sequences,
% whereas the criterion in Lemma~\ref{lem:columnfamily} applies only
% to sequences of the form \eqref{eq:columnfamily}.

% Adjoining a zero row to the position maps gives a difference
% matrix over $\Z_N$ \cite{jungnickel}. We use Quinn's subgroup
% construction \cite[Thm.~2.1]{quinn} with the subgroup $a\Z_{ab}$
% of order $b$ and quotient of order $a$. The factors $a,b$ need
% not be coprime.

A $(\mathbb{Z}_N,m,1)$-difference matrix \cite{jungnickel} is an $m\times N$
matrix over $\mathbb{Z}_N$ in which the componentwise difference
of any two distinct rows is a permutation of $\mathbb{Z}_N$.
By Lemma~\ref{lem:position}, adjoining an all-zero row to the position
maps of a $k$-row CFA of order $N$ yields a
$(\mathbb{Z}_N,k+1,1)$-difference matrix.
Conversely, deleting the all-zero row from a normalized
$(\mathbb{Z}_N,k+1,1)$-difference matrix yields the position
maps of a $k$-row CFA of order $N$.
Under this equivalence, the following lemma is a special case of
Buratti's composition construction for difference matrices \cite{Buratti1998}.

\begin{lemma}\label{thm:lift}\cite{Buratti1998}\cite{{quinn}}
Let $\mathcal{C}_1$ and $\mathcal{C}_2$ be two $k$-row CFAs
of orders $a$ and $b$, respectively, where $a,b\geq2$.
For each $0\leq i<k$, let $f_i$ and $h_i$ denote the
position maps of row $i$ of $\mathcal{C}_1$ and
$\mathcal{C}_2$, respectively.
For $0\le x<a$ and $ 0\le y<b$,
define 
$ R_i(x+ay)=f_i(x)+a h_i(y).
$
Then  $R_i$ are the position maps of a CFA of order $ab$. Hence
$
 F_c(ab)\ge\min\{F_c(a),F_c(b)\} $ and $
 F_c(N^t)\ge F_c(N)
$
for any $t\ge1$. 
\end{lemma}
% \begin{proof}
% Each $R_i$ permutes the two digits independently. Suppose
% $R_i-R_k$ takes the same value at $x+ay$ and $x'+ay'$ modulo
% $ab$, where $i\ne k$. Reduction modulo $a$ gives
% $(f_i-f_k)(x)=(f_i-f_k)(x')$ in $\Z_a$, so $x=x'$ by
% Lemma~\ref{lem:position}. The low-digit terms now cancel as integers.
% Dividing the resulting congruence by $a$ reduces the modulus to $b$
% and gives $(h_i-h_k)(y)=(h_i-h_k)(y')$ in $\Z_b$. Thus $y=y'$,
% proving injectivity of $R_i-R_k$. Apply Lemma~\ref{lem:position}
% and take the smaller of the two available row counts. Iteration
% gives the second inequality.
% \end{proof}

\subsection{Mutually Unbiased Bases}\label{subsec:mub}

For $x,y\in\C^L$, define the inner product by
$
 \langle x,y\rangle
 =\sum_{n\in\Z_L}\overline{x(n)}y(n).
$
Two orthonormal bases $\mathcal B$ and $\mathcal B'$ of $\C^L$ are \emph{mutually unbiased} if $|\langle b,b'\rangle|=L^{-1/2}$ for every $b\in\mathcal B$ and $b'\in\mathcal B'$.
 There are at most $L+1$
pairwise mutually unbiased bases in $\C^L$, and this bound is
attained for prime-power $L$ \cite{wootters}.

Let $\mathcal E=\{e_n:n\in\Z_L\}$ be the standard basis and
$\mathcal F=\{w_k:k\in\Z_L\}$ the Fourier basis, where
$w_k(n)=L^{-1/2}\zeta_L^{-kn}$. These bases are mutually unbiased
since $|\langle e_n,w_k\rangle|=L^{-1/2}$. For dimension six,
we have the following bound.

\begin{lemma}\cite{grassl}\cite{jaming}\label{lem:mub-six}
A set of pairwise mutually unbiased bases in $\C^6$ containing
$\mathcal E$ and $\mathcal F$ has at most three members.
\end{lemma}

\subsection{Cyclotomic Field Descent}\label{subsec:cyclotomic-background}

% The proof of Theorem~\ref{thm:arith} uses field descent to express
% a Fourier coefficient as a root of unity times an element of a
% smaller field. A basis over that field then identifies the column
% that contributes to the coefficient.

For a positive integer $m$, let 
$
 \Z[\zeta_m]
 =\left\{\sum_{r=0}^{\varphi(m)-1}a_r\zeta_m^r:
          a_r\in\Z\right\}
$
denote the ring of cyclotomic integers generated by $\zeta_m$.
Similarly, $\Q(\zeta_m)$ is the cyclotomic field generated by $\zeta_m$ over $\Q$. For a $q$-phase
sequence $g$ of length $L$,  it   can be seen that $\widehat g(k)\in\Z[\zeta_d]$,   where $d=\operatorname{lcm}(q,L)$. The next lemma is a consequence
of Schmidt's field-descent theorem \cite{schmidt},
\cite{schmidt1999}.

\begin{lemma}{\cite{schmidt}\cite{schmidt1999}
}\label{lem:descent}
Let $p$ be a prime and $a,b,m$ positive integers with $\gcd(p,m)=1$.
Assume $a\ge2$ if $p=2$. If $X\in\Z[\zeta_{p^a m}]$ satisfies
$X\overline X=p^b$, then for some $e\in\Z$,
\[
 X=\zeta_{p^a}^{e}Y,\qquad
 Y\in
 \begin{cases}
  \Z[\zeta_{pm}],&p\text{ odd},\\
  \Z[\zeta_{4m}],&p=2.
 \end{cases}
\]
\end{lemma}
% \begin{proof}
% We may assume $p^a m\not\equiv2\pmod4$. Indeed, the only case
% to consider is $p$ odd and $m=2m_0$ with $m_0$ odd. For odd $d$,
% the identities $\zeta_{2d}^2=\zeta_d$ and
% $\zeta_{2d}=-\zeta_d^{(d+1)/2}$ give
% $\Z[\zeta_{2d}]=\Z[\zeta_d]$. Applying this equality with
% $d=p^am_0$ and $d=pm_0$ shows that replacing $m$ by $m_0$
% leaves both rings in the assertion unchanged.

% By the formulation of Do Duc and Schmidt \cite[Result~3.4]{duc},
% we can write $X=\zeta_{p^a m}^{j}W$, where either
% $W=Z$ or $W=\Theta Z$ for some $Z\in\Z[\zeta_m]$.
% Here $\Theta\in\Z[\zeta_{pm}]$ for odd $p$, and
% $\Theta=1-\zeta_4$ for $p=2$. Thus $W$ belongs to the stated
% ring in either case. Choose integers $u,v$ with $up^a+vm=1$.
% Then
% \[
%  X=\zeta_{p^a}^{jv}\bigl(\zeta_m^{ju}W\bigr).
% \]
% Since the factor in parentheses belongs to the same ring as $W$,
% we may take $e=jv$ and $Y=\zeta_m^{ju}W$.
% \end{proof}

\begin{lemma}\label{lem:basis}
Let $P=p^s$, where $p$ is prime and $s\ge1$, and let $m\ge1$ with
$\gcd(m,p)=1$. Set $K=\Q(\zeta_{Pm})$ and $E=\Q(\zeta_{P^2m})$.
For each integer $\ell$ with $\gcd(\ell,p)=1$,
\[
 1,\ \zeta_{P^2}^{\ell},\ \ldots,\ \zeta_{P^2}^{\ell(P-1)}
\]
form a basis of $E$ over $K$.
\end{lemma}
\begin{proof}
Since $Pm\mid P^2m$, the cyclotomic degree formula
\cite[Ch.~2]{washington} gives
\[
 [E:K]=\frac{\varphi(P^2m)}{\varphi(Pm)}
 =\frac{p^{2s-1}(p-1)\varphi(m)}{p^{s-1}(p-1)\varphi(m)}=P.
\]
Here $\varphi$ is  Euler's  totient function. The element
$\alpha=\zeta_{P^2}^{\ell}$ has order $P^2$ since $\gcd(\ell,p)=1$.
As $\zeta_m\in K$ and $\gcd(P^2,m)=1$, the product
$\alpha\zeta_m$ has order $P^2m$. Thus $K(\alpha)=E$, and the
minimal polynomial of $\alpha$ over $K$ has degree $P$.
Consequently, $1,\alpha,\ldots,\alpha^{P-1}$ are linearly
independent over $K$ and 
form a basis of $E$ over $K$.
\end{proof}

\section{Upper Bounds on the Size of Sarwate-Optimal Families}\label{sec:bounds}

In this section, we give two upper bounds on the size of
Sarwate-optimal families of perfect sequences.
We first derive a general upper bound on $A(L)$ by exploiting
the connection between perfect sequences and mutually unbiased
bases, and determine the exact values of $A(L)$ for $L=4,6$.
We then establish a sharper upper bound on $A(q,p^{2s})$
under the condition $v_p(q)=s$ by combining cyclotomic field
descent with Fourier analysis.
% Finally, we relate these bounds to the maximum number of rows
% in circular Florentine arrays and discuss their implications
% for different phase alphabets.

\subsection{A General Upper Bound and Its Sharpness
at Prime Lengths}

In this subsection, we  give  a general upper bound on $A(L)$ by relating
Sarwate-optimal families of perfect sequences to mutually
unbiased bases.
The key observation is that a Sarwate-optimal family of $M$
unimodular perfect sequences of length $L$, together with the
standard and Fourier bases, gives rise to $M+2$ mutually
unbiased bases in $\mathbb{C}^L$.
This leads to the following improvement over the bound of
Wang et al.~\cite{wang}.

\begin{theorem}\label{thm:general}
For every integer $L\ge2$, $A(L)\le L-1$.
\end{theorem}
\begin{proof}
Let $\{g_1,\ldots,g_M\}$ be a Sarwate-optimal family
of unimodular perfect sequences of length $L$.
For each $1\leq i\leq M$, let
$ b_{i,\tau}(n)=\frac{1}{\sqrt L}g_i(n+\tau)$ and 
$
 \mathcal B_i=\{b_{i,\tau}:\tau\in\Z_L\}$.
Since $g_i$ is perfect, its normalized cyclic shifts
form an orthonormal basis $\mathcal B_i$ of $\C^L$.
Moreover, the unimodularity of $g_i$ and the flatness
of its Fourier spectrum (Lemma~\ref{lem:flat}) imply
that $\mathcal B_i$ is mutually unbiased to
$\mathcal E$ and $\mathcal F$, respectively
\cite{bengtsson2007}.

For any $i\ne h$ and $\tau,\sigma\in\Z_L$, the
Sarwate optimality of the family and
Lemma~\ref{lem:flat} imply that
$ \left|\langle b_{i,\tau},b_{h,\sigma}\rangle\right|
 =\frac{1}{L}
   \left|C_{g_i,g_h}(\sigma-\tau)\right|
 =\frac{1}{\sqrt L}.
$
Hence $\mathcal B_i$ and $\mathcal B_h$ are mutually
unbiased.

Since $\mathcal E$ and $\mathcal F$ are also mutually
unbiased, we obtain $M+2$ mutually unbiased bases
in $\C^L$. By the upper bound of Wootters and Fields
\cite{wootters}, we have
$
 M+2\leq L+1,
$
which gives $M\leq L-1$.   
\end{proof}

\begin{corollary}\label{rem:prime-sharp}
For every prime $p$, $A(p)=p-1$. If $p$ is odd, then
$A(p,p)=p-1$.
\end{corollary}
\begin{proof}
For odd $p$, the $p$-phase Chu family \cite{chu,popovic} gives the lower bound $p-1$. Consequently,
$
 p-1\le A(p,p)\le A(p)\le p-1,
$
where the last inequality follows from Theorem~\ref{thm:general}.
For $p=2$, the sequence $g=(1,i)$ is perfect since $C_{g,g}(1)=0$. Thus  $ A(2)=1$. This completes the proof. 
\end{proof}

% For odd $p$ and $p\mid q$, \eqref{eq:alphabet} now gives
% $A(p,p)\le A(q,p)\le A(p)$, so $A(q,p)=p-1$. To compare the two
% arguments mentioned in the Introduction, consider the
% classification of Hiranandani and Schlenker
% \cite[Thm.~3.1]{hiranandani} for $q=p$ and its extension by
% Leung, Chue, and Zhao \cite{leung2025} to $p\mid q$; see also
% \cite[Result~1.1(a)]{lsz}. Every such $q$-phase perfect sequence
% has the form
% \[
%  g(n)=\omega\zeta_p^{an^2+bn},
%  \qquad \omega\in\mu_q,\quad a\in\Z_p^\times,\quad b\in\Z_p.
% \]
% If $h(n)=\omega'\zeta_p^{an^2+b'n}$ has the same quadratic
% coefficient, take $\tau=(b-b')/(2a)$. Then $2a\tau+b'=b$, and
% \[
%  h(n+\tau)=\frac{\omega'}{\omega}\,
%             \zeta_p^{a\tau^2+b'\tau}g(n).
% \]
% Hence $|C_{g,h}(\tau)|=p>\sqrt p$. Each of the $p-1$ possible
% quadratic coefficients can therefore occur at most once in a
% Sarwate-optimal family. In contrast, the proof of
% Theorem~\ref{thm:general} applies whether or not the entries are
% roots of unity.

% At composite lengths the general bound can be strict.
% In dimension four, for example, the classification in
% \cite[Sec.~3]{brierley} rules out four mutually unbiased bases
% containing both $\mathcal E$ and $\mathcal F$. We give a direct
% argument for length four, which also handles the exceptional
% case $P=2$ in Theorem~\ref{thm:arith}.

The classification of mutually unbiased bases in
dimension 4 by Brierley et al.~\cite{brierley}
implies that the standard and Fourier bases cannot
be extended to a set of four pairwise mutually
unbiased bases.
Thus, $A(4)+2\leq3$, i.e., 
 $A(4)\leq1$.
We give an elementary proof of the following
result using only correlation identities.

\begin{lemma}\label{lem:four}
$A(4)=1$.
\end{lemma}

\begin{proof}
Let $g$ be a unimodular perfect sequence of length 4. Without loss of generality,  let $g(0)=1$.
It was shown in  \cite{lsz} 
that $g$ has the form of 
$
 g=(1,u,b,-bu),
 $
 where $|u|=1$ and $ b\in\{1,-1\}$. 
 To see this,  
set $z_j=\overline{g(j)}g(j+1)$ for $j\in\Z_4$. Since
$z_j=g(j+1)/g(j)$, we have $\prod_{j=0}^3 z_j=1$ and
$z_jz_{j+1}=\overline{g(j)}g(j+2).$ The two zero autocorrelations
at shifts $1$ and $2$ give
\begin{align*}
 0=C_{g,g}(1)&=(z_0+z_2)+(z_1+z_3),\\
 0=C_{g,g}(2)&=z_0z_1+z_1z_2+z_2z_3+z_3z_0
              =(z_0+z_2)(z_1+z_3).
\end{align*}
 Thus,  $z_2=-z_0$ and $z_3=-z_1$. It follows that
$(z_0z_1)^2=\prod_{j=0}^3z_j=1$. Let  $u=z_0$ and $b=z_0z_1$. Then 
 $
 g=(1,z_0,z_0z_1,z_0z_1z_2)=(1,u,b,-bu),
$
where $|u|=1$ and $ b\in\{1,-1\}.$
Let $h=(1,v,c,-cv)$ be a second normalized perfect sequence. 
% where $|v|=1$ and $ c\in\{1,-1\}.$
At shifts $0$ and $1$ we have
\begin{align*}
 C_{g,h}(0)&=1+\overline u v+bc+bc\overline u v
           =(1+bc)(1+\overline u v),\\
 C_{g,h}(1)&=v+c\overline u-bcv-b\overline u
           =(1-bc)v+(c-b)\overline u.
\end{align*}
If $c=-b$, then $C_{g,h}(0)=0$; if $c=b$, then $C_{g,h}(1)=0$.
% Both cases contradict the requirement $|C_{g,h}(\tau)|=2$ at every
% shift in Lemma~\ref{lem:flat}. 
Hence $A(4)\le 1$. On the other hand, the sequence
$(1,1,-1,1)$  is a perfect sequence of length 4. Thus $A(4)=1$.
\end{proof}

\begin{corollary}\label{cor:six}
$A(6)=1$.
\end{corollary}
\begin{proof}
By the argument in the proof of Theorem~\ref{thm:general},
a Sarwate-optimal pair of perfect sequences of length six
would yield four mutually unbiased bases in $\C^6$,
including the standard and Fourier bases.
This would contradict Lemma~\ref{lem:mub-six}. 
% For existence, take the Chu sequence $g(n)=\exp(\pi i n^2/6)$
% \cite{chu}. Since $(n+6)^2-n^2=12n+36$, we have $g(n+6)=g(n)$.
% At each nonzero shift $\tau\in\Z_6$,
% \[
%  C_{g,g}(\tau)
%  =\sum_{n=0}^5\exp\!\left(\frac{\pi i}{6}(2n\tau+\tau^2)\right)
%  =\exp(\pi i\tau^2/6)\sum_{n=0}^5\zeta_6^{n\tau}=0,
% \]
% where the geometric sum vanishes because $\zeta_6^\tau\ne1$.
\end{proof}

\subsection{An Improved Upper Bound for Perfect Polyphase Sequences
of Length \texorpdfstring{$p^{2s}$}{p to the power 2s}}

The upper bound in Theorem~\ref{thm:general} holds for arbitrary
unimodular perfect sequences. When the phase alphabet is
restricted to the $q$th roots of unity, a significantly sharper
bound can be obtained for certain sequence lengths.
Let $P=p^s$, where $p$ is a prime and $s\geq 1$.
By Proposition~\ref{prop:existence}, a $q$-phase perfect sequence
of length $P^2$ exists if and only if $P\mid q$.
We focus on the case $q=mP$ with
$\gcd(m,p)=1$.

\begin{theorem}\label{thm:arith}
For every prime $p$ and all positive integers $m,s$ with $\gcd(m,p)=1$,
\begin{equation}\label{eq:arith-bound}
 A(mp^s,p^{2s})\le p^s-1.
\end{equation}
\end{theorem}

% \paragraph{Proof outline.}
% Suppose $P>2$. Arrange each sequence $g$ in $P$ columns of length
% $P$, with entry $g(j+Pt)$ in row $t$ and column $j$. We associate
% with each unit frequency $\ell$ a column $j_g(\ell)$.
% Lemma~\ref{lem:column-injection} uses the perfect autocorrelation
% of $g$ to show that distinct unit frequencies correspond to
% distinct columns. Lemma~\ref{lem:difference-injection} uses optimal
% crosscorrelation to show that the same holds for the differences
% $j_h(\ell)-j_g(\ell)$ of column positions.
% The first property makes
% \[
%  r_g=j_g(P-1)-j_g(1)\quad\text{in }\Z_P
% \]
% nonzero. The second makes these residues distinct for different
% sequences. Counting the possible values of $r_g$ then proves the
% bound. The case $P=2$ follows separately from Lemma~\ref{lem:four}.

% \paragraph{Column Fourier coefficients.}

To prove Theorem~\ref{thm:arith}, we consider the
multiplicative group of units modulo $P$, defined by
$
 \Z_P^\times=\{\ell\in\Z_P:\gcd(\ell,P)=1\}.
$
For each $q$-phase perfect sequence $g$ of length $P^2$,
we associate each frequency $\ell\in\Z_P^\times$
with a unique column position $j_g(\ell)\in\Z_P$.
We first show that the resulting map
$j_g:\Z_P^\times\to\Z_P$ is injective.
We then establish the injectivity of the difference
map $j_h-j_g$ whenever $g$ and $h$ attain the
Sarwate bound.
Finally, we fix two distinct frequencies
$\ell_1,\ell_2\in\Z_P^\times$ and show that
the differences
$
 j_g(\ell_2)-j_g(\ell_1)
$
are nonzero and pairwise distinct as $g$ ranges
over the family.
Since $\Z_P$ contains exactly $P-1$ nonzero
elements, the desired upper bound follows.
 
Let $K=\Q(\zeta_{Pm})$, $E=\Q(\zeta_{P^2m})$, and
$
 U=\{\ell\in\Z:1\leq\ell<P,\ p\nmid\ell\}.
$
Thus, $U$ is the set of least positive representatives
of the elements of $\Z_P^\times$.
For a $K$-valued sequence $x$ of length $P^2$, arrange its
entries row by row into a $P\times P$ matrix
\begin{equation}\label{eq:matrix-representation}
 X=\bigl(x(j+Pt)\bigr)_{0\leq t,j<P}
 =
 \begin{pmatrix}
 x(0) & x(1) & \cdots & x(P-1)\\
 x(P) & x(P+1) & \cdots & x(2P-1)\\
 \vdots & \vdots & \ddots & \vdots\\
 x(P^2-P) & x(P^2-P+1) & \cdots & x(P^2-1)
 \end{pmatrix},
\end{equation}
where $t$ and $j$ denote the row and column indices,
respectively.
For each $j\in\Z_P$, define the length-$P$ Fourier transform
of the $j$th column of $X$ by
\begin{equation}\label{eq:column-fourier}
 S_{x,j}(r)=\sum_{t=0}^{P-1}x(j+Pt)\zeta_P^{rt},
 \qquad r\in\Z_P.
\end{equation}
Since $\zeta_P\in K$, we have $S_{x,j}(r)\in K$ for all
$j,r\in\Z_P$.
For any $k\in\Z_{P^2}$, we have 
\begin{align*}
 \widehat{x}(k)
 &=\sum_{j=0}^{P-1}\sum_{t=0}^{P-1}
     x(j+Pt)\zeta_{P^2}^{k(j+Pt)}\\
 &=\sum_{j=0}^{P-1}\zeta_{P^2}^{kj}
     \sum_{t=0}^{P-1}x(j+Pt)\zeta_P^{kt}\\
 &=\sum_{j=0}^{P-1}\zeta_{P^2}^{kj}
     S_{x,j}(k\bmod P).
\end{align*}
In particular, for each $\ell\in U$, we have
\begin{equation}\label{eq:column-expansion}
 \widehat{x}(\ell)
 =\sum_{j=0}^{P-1}\zeta_{P^2}^{\ell j}S_{x,j}(\ell).
\end{equation}
Since $\gcd(\ell,p)=1$, Lemma~\ref{lem:basis} shows that
\[
 1,\ \zeta_{P^2}^{\ell},\ \ldots,\
 \zeta_{P^2}^{\ell(P-1)}
\]
form a basis of $E$ over $K$.
As $S_{x,j}(\ell)\in K$ for every $j\in\Z_P$,
\eqref{eq:column-expansion} is the unique representation of
$\widehat{x}(\ell)$ as a linear combination of these basis
elements over $K$.
We refer to $S_{x,j}(\ell)$ as the \emph{column Fourier
coefficient} of $x$ at column $j$ and frequency $\ell$.

% This uniqueness, together with cyclotomic field descent,
% will enable us to show that, for a $q$-phase perfect sequence,
% exactly one of the $P$ column Fourier coefficients
% $S_{x,j}(\ell)$ is nonzero for each $\ell\in U$.

\begin{lemma}\label{lem:column-injection}
Let $g$ be a $q$-phase perfect sequence of length $P^2$.
The following statements hold.
\begin{enumerate}[label=\roman*),leftmargin=*]
\item For each $\ell\in U$, exactly one of the $P$ column
Fourier coefficients $S_{g,j}(\ell)$, $j\in\Z_P$, is nonzero,
and its magnitude is $P$. More precisely, there exists a unique
column index $j_g(\ell)\in\Z_P$ such that
\begin{equation}\label{eq:unique-column}
 |S_{g,j}(\ell)|=
 \begin{cases}
 P,&j=j_g(\ell),\\
 0,&j\ne j_g(\ell).
 \end{cases}
\end{equation}

\item For each $\ell\in U$, let $u_g(\ell)=g(j_g(\ell))$.
Then for any $0\leq t<P$, 
\begin{equation}\label{eq:tone-selected}
 g(j_g(\ell)+Pt)=u_g(\ell)\zeta_P^{-\ell t}.
\end{equation}
Moreover, the corresponding column Fourier coefficient
and the Fourier coefficient of $g$ at frequency $\ell$
are given by
\begin{align}
 S_{g,j_g(\ell)}(\ell)
 &=P u_g(\ell), \textit{ and }\label{eq:selected-coefficient}\\
 \widehat{g}(\ell)
 &=P u_g(\ell)\zeta_{P^2}^{\ell j_g(\ell)},
 \label{eq:g-selected}
\end{align}
respectively. 

\item For any $\ell_1,\ell_2\in U$ with $ \ell_1\ne \ell_2$,
the unique nonzero column Fourier coefficients at 
$\ell_1$ and $\ell_2$ occur in distinct columns, i.e.,
$
 j_g(\ell_1)\ne j_g(\ell_2).
$
Consequently, the map $j_g:U\to\Z_P$ is injective.
We refer to the injective map $j_g$ as the
\emph{column position map} of $g$.
\end{enumerate}
\end{lemma}
\begin{proof}
\textit{i)}
Fix $\ell\in U$. Since $g$ is a $q$-phase sequence with
$q=mP$ and $\gcd(m,p)=1$, we have
$
 \widehat{g}(\ell)
 \in\Z[\zeta_{P^2m}].
$
Moreover, since $g$ is perfect, Lemma~\ref{lem:flat} gives
$
 \widehat{g}(\ell)\overline{\widehat{g}(\ell)}
 =P^2=p^{2s}.
$
Applying Lemma~\ref{lem:descent} with $a=b=2s$, we obtain
\begin{equation}\label{eq:descended-g}
 \widehat{g}(\ell)=\zeta_{P^2}^{e_\ell}Y_\ell
\end{equation}
for some $e_\ell\in\Z$ and $Y_\ell\in K$ with $|Y_\ell|=P$.
Indeed, if $p$ is odd, then
$\Z[\zeta_{pm}]\subseteq K$ since $p\mid P$.
If $p=2$, then $P>2$ implies $4\mid P$, and hence
$\Z[\zeta_{4m}]\subseteq K$.

Since $\gcd(\ell,P)=1$, there exists a unique
$d\in\{0,1,\ldots,P-1\}$ such that
\[
 \ell d\equiv e_\ell\pmod P.
\]
Thus  $e_\ell=\ell d+Pb_\ell$ for some $b_\ell\in\Z$. Therefore, 
we can rewrite \eqref{eq:descended-g} as
\begin{equation}\label{eq:single-basis}
 \widehat{g}(\ell)
 =\zeta_{P^2}^{\ell d}\zeta_P^{b_\ell}Y_\ell
 =\zeta_{P^2}^{\ell d}V_\ell,
\end{equation}
where $V_\ell=\zeta_P^{b_\ell}Y_\ell\in K$ and
$|V_\ell|=P$.

On the other hand, by \eqref{eq:column-expansion},
$
 \widehat{g}(\ell)
 =\sum_{j=0}^{P-1}
   \zeta_{P^2}^{\ell j}S_{g,j}(\ell).
$
Since $\{\zeta_{P^2}^{\ell j}:0\leq j<P\}$ forms a basis
of $E$ over $K$, we have 
\[
 S_{g,j}(\ell)=
 \begin{cases}
 V_\ell,&j=d,\\
 0,&j\ne d.
 \end{cases}
\]
 The unique column index corresponding
to the nonzero column Fourier coefficient at  $\ell$
is given by
$ j_g(\ell)=d=\ell^{-1}e_\ell\bmod P,
$
where $\ell^{-1}$ denotes the multiplicative inverse of
$\ell$ modulo $P$.
This proves \eqref{eq:unique-column}.

\medskip
\noindent\textit{ii)}
Let $d=j_g(\ell)$. By \eqref{eq:column-fourier} and
\eqref{eq:unique-column}, we have
\[
 \left|\sum_{t=0}^{P-1}g(d+Pt)\zeta_P^{\ell t}\right|
 =|S_{g,d}(\ell)|=P.
\] 
Lemma~\ref{lem:unit-sum}  (setting $z_t=g(d+Pt)\zeta_P^{\ell t}$ for any $0\le t\le P-1$)  shows that  
$
 g(d+Pt)\zeta_P^{\ell t}=g(d).
$
Thus, 
$
 g(d+Pt)=g(d)\zeta_P^{-\ell t}
        =u_g(\ell)\zeta_P^{-\ell t},
$
which proves \eqref{eq:tone-selected}.
Consequently,
\[
 S_{g,d}(\ell)
 =\sum_{t=0}^{P-1}g(d+Pt)\zeta_P^{\ell t}
 =Pg(d)=P u_g(\ell),
\]
proving \eqref{eq:selected-coefficient}.
Substituting this expression into
\eqref{eq:column-expansion} and using
\eqref{eq:unique-column}, we obtain
\[
 \widehat{g}(\ell)
 =\zeta_{P^2}^{\ell d}S_{g,d}(\ell)
 =P u_g(\ell)\zeta_{P^2}^{\ell j_g(\ell)}.
\]
This completes the proof of  \eqref{eq:g-selected}.

\medskip
\noindent\textit{iii)}
Suppose that $j_g(\ell_1)=j_g(\ell_2)=d$ for some
$\ell_1,\ell_2\in U$.
Taking $t=1$ in \eqref{eq:tone-selected} gives
\[
 g(d+P)=g(d)\zeta_P^{-\ell_1}
       =g(d)\zeta_P^{-\ell_2}.
\]
Since $g(d)\ne0$, we have
$
 \zeta_P^{-\ell_1}=\zeta_P^{-\ell_2},
$
which implies $\ell_1\equiv\ell_2\pmod P$.
As $1\leq\ell_1,\ell_2<P$, it follows that
$\ell_1=\ell_2$.
Therefore, the map $j_g:U\to\Z_P$ is injective.
\end{proof}

Lemma~\ref{lem:column-injection} shows that the matrix
representation of every $q$-phase perfect sequence of length
$P^2$ contains at least $\varphi(P)=p^s-p^{s-1}$ distinct columns
that are scalar multiples of Fourier vectors.
The next lemma shows that if two such sequences attain the
Sarwate bound, then the difference of their column position
maps is also injective.

\begin{lemma}\label{lem:difference-injection}
Let $g$ and $h$ be two distinct $q$-phase perfect sequences
of length $P^2$, and let $j_g:U\to\Z_P$ and $j_h:U\to\Z_P$
be their respective column position maps defined in
Lemma~\ref{lem:column-injection}.
If $g$ and $h$ attain the Sarwate bound, i.e.,
$ \max_{\tau\in\Z_{P^2}}|C_{g,h}(\tau)|=P,
$
then the difference of their column position maps,
defined by
\begin{equation}\label{eq:diff-injection}
 d_{g,h}:U\longrightarrow\Z_P,\qquad
 d_{g,h}(\ell)=j_h(\ell)-j_g(\ell),
\end{equation}
is injective. Equivalently, for any two distinct frequencies
$\ell_1,\ell_2\in U$, we have
\[
 j_h(\ell_1)-j_g(\ell_1)
 \not\equiv
 j_h(\ell_2)-j_g(\ell_2)\pmod P.
\]
\end{lemma}
\begin{proof}
Define the normalized crosscorrelation sequence $c$ of
length $P^2$ by
\[
 c(\tau)=\frac{1}{P}C_{g,h}(\tau),
 \qquad \tau\in\Z_{P^2}.
\]
Since $g$ and $h$ attain the Sarwate bound,
Lemma~\ref{lem:flat} implies that
\[
 |C_{g,h}(\tau)|=P
 \qquad \text{for all }\tau\in\Z_{P^2}.
\]
Thus, $c$ is unimodular.
Moreover, since $g$ and $h$ are $q$-phase sequences, we have
\[
 c(\tau)=\frac{1}{P}\sum_{n=0}^{P^2-1}
 \overline{g(n)}h(n+\tau)\in\Q(\zeta_q)=K.
\]
Hence, the column Fourier expansion
\eqref{eq:column-expansion} can  also be  applied  to the normalized crosscorrelation sequence $c$. Thus,
\begin{equation}\label{eq:cross-single-basis222}
 \widehat{c}(\ell)
 =\sum_{j=0}^{P-1}
   \zeta_{P^2}^{\ell j}S_{c,j}(\ell).
\end{equation}

For any $\ell\in U$, by  \eqref{eq:cross-spectrum} and \eqref{eq:g-selected},
we obtain
\begin{align}
 \widehat{c}(\ell)
 &=\frac{1}{P}\overline{\widehat{g}(\ell)}
                    \widehat{h}(\ell)\notag\\
 &=P\overline{u_g(\ell)}u_h(\ell)
   \zeta_{P^2}^{\ell(j_h(\ell)-j_g(\ell))}.
 \label{eq:normalized-cross-spectrum}
\end{align}
Define $d_{g,h}(\ell) = j_h(\ell)-j_g(\ell)$, and 
let 
$
 d\equiv d_{g,h}(\ell) \pmod P,
 $
 where $ 0\leq d<P.$
Then 
\[
 j_h(\ell)-j_g(\ell)=d+Pb_\ell
\]
for some $b_\ell\in\Z$. Then
\begin{equation}\label{eq:cross-single-basis}
 \widehat{c}(\ell)=\zeta_{P^2}^{\ell d}W_\ell,
\end{equation}
where
$ W_\ell=P\overline{u_g(\ell)}u_h(\ell)\zeta_P^{\ell b_\ell}\in K,
$ and $|W_\ell|=P.$
Since $\{\zeta_{P^2}^{\ell j}:0\leq j<P\}$ forms a basis
of $E$ over $K$, by \eqref{eq:cross-single-basis222} and \eqref{eq:cross-single-basis},  we have 
\begin{equation}\label{eq:cross-unique-column}
 S_{c,j}(\ell)=
 \begin{cases}
 W_\ell,&j=d,\\
 0,&j\ne d.
 \end{cases}
\end{equation}
Thus, $d_{g,h}(\ell)$ is precisely the column index of
the unique nonzero column Fourier coefficient of $c$
at frequency $\ell$.

By \eqref{eq:column-fourier} and
\eqref{eq:cross-unique-column}, we have
\[
 \left|\sum_{t=0}^{P-1}c(d+Pt)\zeta_P^{\ell t}\right|
 =|S_{c,d}(\ell)|=|W_\ell|=P.
\]
As in the proof of Lemma \ref{lem:column-injection},   Lemma~\ref{lem:unit-sum} gives     
\begin{equation}\label{eq:cross-tone}
 c(d+Pt)=c(d)\zeta_P^{-\ell t}
\end{equation}
for any $0\leq t<P$.
Finally, suppose that
$d_{g,h}(\ell_1)=d_{g,h}(\ell_2)=d$
for some $\ell_1,\ell_2\in U$.
Taking $t=1$ in \eqref{eq:cross-tone} gives
\[
 c(d+P)=c(d)\zeta_P^{-\ell_1}
       =c(d)\zeta_P^{-\ell_2}.
\]
Since $|c(d)|=1$, we obtain
$\zeta_P^{-\ell_1}=\zeta_P^{-\ell_2}$,
which implies $\ell_1\equiv\ell_2\pmod P$.
As $1\leq\ell_1,\ell_2<P$, we conclude that
$\ell_1=\ell_2$.
Therefore, the map $d_{g,h}:U\to\Z_P$ is injective.
\end{proof}

\begin{proof}[Proof of Theorem~\ref{thm:arith}]
Let $P=p^s$. If $P=2$, then Lemma~\ref{lem:four} gives
\[
 A(2m,4)\leq A(4)=1=P-1.
\]
Hence, it suffices to consider the case $P>2$.

Let $\mathcal S$ be a Sarwate-optimal family of $mP$-phase
perfect sequences of length $P^2$.
Since $P>2$, we have $|U|=\varphi(P)\geq 2$.
Fix any two distinct frequencies $\ell_1,\ell_2\in U$.
For each $g\in\mathcal S$, let $j_g:U\to\Z_P$ be its
column position map defined in Lemma~\ref{lem:column-injection},
and define
\begin{equation}\label{eq:column-distance}
 r_g=j_g(\ell_2)-j_g(\ell_1)\in\Z_P.
\end{equation}
 Lemma~\ref{lem:column-injection} shows that  the map $j_g$ is
injective. Since $\ell_1\ne\ell_2$, we have
$
 j_g(\ell_1)\ne j_g(\ell_2),
$
and hence $r_g\ne0$.

Next, we show that  for any $g,h\in\mathcal S$ with $g\ne h$,   $r_g\ne  r_h$. 
Since $\mathcal S$ is Sarwate-optimal, Lemma~\ref{lem:difference-injection}
implies that the map
\[
 d_{g,h}:U\longrightarrow\Z_P,\qquad
 \ell\longmapsto j_h(\ell)-j_g(\ell)
\]
is injective. In particular,
\[
 j_h(\ell_1)-j_g(\ell_1)
 \not\equiv
 j_h(\ell_2)-j_g(\ell_2)\pmod P.
\]
Hence, 
\[
 j_h(\ell_2)-j_h(\ell_1)
 \not\equiv
 j_g(\ell_2)-j_g(\ell_1)\pmod P,
\]
which means 
$r_h\ne r_g$.

Therefore, the map
\[
 \mathcal S\longrightarrow\Z_P\setminus\{0\},
 \qquad g\longmapsto r_g
\]
is injective. Since $\Z_P$ contains exactly $P-1$
nonzero elements, we obtain
$
 |\mathcal S|\leq P-1,
$
i.e., 
\[
 A(mp^s,p^{2s})\leq P-1=p^s-1.
\]
This completes the proof.
\end{proof}

\begin{remark}\label{rem:partial-dm}
Let $P=p^s>2$ and let $\mathcal S=\{g_1,\ldots,g_M\}$
be a Sarwate-optimal family of $mP$-phase perfect
sequences of length $P^2$, where $\gcd(m,p)=1$.
Let 
$\Z_P^\times=\{\ell_1,\ldots,\ell_{\varphi(P)}\}$
and consider the $(M+1)\times\varphi(P)$ matrix
\[
 D=
 \begin{pmatrix}
 0 & 0 & \cdots & 0\\
 j_{g_1}(\ell_1) & j_{g_1}(\ell_2)
 & \cdots & j_{g_1}(\ell_{\varphi(P)})\\
 \vdots & \vdots & \ddots & \vdots\\
 j_{g_M}(\ell_1) & j_{g_M}(\ell_2)
 & \cdots & j_{g_M}(\ell_{\varphi(P)})
 \end{pmatrix}
\]
over $\Z_P$.
By Lemmas~\ref{lem:column-injection}
and~\ref{lem:difference-injection}, the componentwise
difference of any two distinct rows of $D$ consists
of $\varphi(P)$ distinct elements of $\Z_P$.
Thus, $D$ satisfies the distinct-difference property
of a $(\Z_P,M+1,1)$-difference matrix, although it
has only $\varphi(P)$ columns.
Hence, the componentwise difference of any two
distinct columns of $D$ consists of $M+1$ distinct
elements of $\Z_P$.
It follows that $M+1\leq P$, recovering the upper
bound in Theorem~\ref{thm:arith}.
\end{remark}

% \begin{remark}
% For a perfect sequence $g$ of the form \eqref{eq:columnfamily}
% with $N=P$, we have
% \[
%  S_{g,j}(\ell)
%  =u_j\sum_{t=0}^{P-1}\zeta_P^{(\pi(j)+\ell)t}
%  =\begin{cases}
%  Pu_j,&\pi(j)\equiv-\ell\pmod P,\\
%  0,&\text{otherwise}.
%  \end{cases}
% \]
% Hence, the column position map satisfies
% $j_g(\ell)=\pi^{-1}(-\ell)$ and extends to a permutation
% of $\Z_P$.
% For arbitrary $mP$-phase perfect sequences with
% $\gcd(m,p)=1$ and $P>2$, Lemma~\ref{lem:column-injection}
% guarantees the existence of at least $\varphi(P)$ columns
% that are scalar multiples of Fourier vectors.
% As demonstrated in the proof of Theorem~\ref{thm:arith},
% the injectivity of the column position maps and their
% pairwise differences on $U$ suffices to establish the
% upper bound $P-1$.
% \end{remark}

The matrix $D$ in Remark~\ref{rem:partial-dm} also
provides a necessary condition for the upper bound
in Theorem~\ref{thm:arith} to be attained.

\begin{corollary}\label{cor:improved-bound}
Let $P=p^s>2$, where $p$ is a prime and $s\geq1$,
and let $m$ be a positive integer with
$\gcd(m,p)=1$.
If $F_c(P)<\varphi(P)-1$, then
\begin{equation}\label{eq:improved-bound}
 A(mP,P^2)\leq
 \begin{cases}
 P-2,& p=2,\\
 P-3,& p\text{ is odd}.
 \end{cases}
\end{equation}
\end{corollary}

\begin{proof}
Let $\mathcal S$ be a Sarwate-optimal family of
$mP$-phase perfect sequences of length $P^2$, and
let $M=|\mathcal S|$.
By Theorem~\ref{thm:arith}, $M\leq P-1$.
We show that if $M=P-1$ or $M=P-2$ (for odd $p$), then  there exists a
$(\Z_P,\varphi(P),1)$-difference matrix, which will lead to $F_c(P)\geq\varphi(P)-1.$

Let $D$ be the matrix associated with $\mathcal S$
in Remark~\ref{rem:partial-dm}, and let
\[
 B=D^{\mathsf T}
  =(b_{i,j})_{\substack{1\leq i\leq\varphi(P)\\
                         1\leq j\leq M+1}}.
\]
By Remark~\ref{rem:partial-dm}, for any two distinct
row indices $i$ and $h$, the $M+1$ differences
$
 b_{i,1}-b_{h,1},b_{i,2}-b_{h,2},\ldots,b_{i,M+1}-b_{h,M+1}$  
are pairwise distinct in $\Z_P$.

\medskip
\noindent\textit{Case 1: $M=P-1$.}
In this case, $B$ has exactly $P$ columns.
For any $i\ne h$, the $P$ differences
$b_{i,j}-b_{h,j}$, $1\leq j\leq P$, are pairwise
distinct and therefore constitute a permutation
of $\Z_P$.
Hence $B$ is a $(\Z_P,\varphi(P),1)$-difference
matrix.

\medskip
\noindent\textit{Case 2: $p$ is odd and $M=P-2$.}
In this case, $B$ has $P-1$ columns.
For each pair of distinct row indices $i$ and $h$,
exactly one element of $\Z_P$, denoted by
$a_{i,h}$, is missing from the $P-1$ differences
$b_{i,j}-b_{h,j}$, i.e., 
$
 \{b_{i,j}-b_{h,j}:1\leq j\leq P-1\}
 =\Z_P\setminus\{a_{i,h}\}.
$
Since $P$ is odd, we have
\[
 \sum_{x\in\Z_P}x
 =\frac{P(P-1)}{2}\equiv0\pmod P.
\]
Consequently,
\begin{align*}
 a_{i,h}
 &=-\sum_{j=1}^{P-1}(b_{i,j}-b_{h,j})\\
 &\equiv-\sum_{j=1}^{P-1}b_{i,j}
   +\sum_{j=1}^{P-1}b_{h,j} \pmod{P}.
\end{align*}

Appending a column $\{b_{i,P}, 1\le i\le \varphi(P)\}$ to
$B$, where
$
 b_{i,P}=-\sum_{j=1}^{P-1}b_{i,j} \pmod{P}. 
$
Then, for every $i\ne h$,
\[
 b_{i,P}-b_{h,P}=a_{i,h}.
\]
It follows that the augmented matrix
\[
 \widetilde B=(b_{i,j})_{\substack{
 1\leq i\leq\varphi(P)\\1\leq j\leq P}}
\]
is a $(\Z_P,\varphi(P),1)$-difference matrix.

\medskip
In either case, we obtain a
$(\Z_P,\varphi(P),1)$-difference matrix.
Subtracting its first row from every row and
deleting the resulting all-zero row yields the
position maps of a CFA of order $P$ with
$\varphi(P)-1$ rows.
Hence
$
 F_c(P)\geq\varphi(P)-1,
$
contradicting the hypothesis.
Therefore, $M\leq P-2$ if $p=2$ and
$M\leq P-3$ if $p$ is odd.
\end{proof}

For $P=2^s$ with $s\geq3$,
Proposition~\ref{prop:fc} gives
$
 F_c(2^s)=1<2^{s-1}-1=\varphi(2^s)-1.
$ Thus, $
 A(m2^s,2^{2s})\leq2^s-2
$ for $s\geq3$ and $ 2\nmid m$. 
Moreover, since $F_c(9)=2<\varphi(9)-1=5$ \cite{zhang2023orthomorphisms},
Corollary~\ref{cor:improved-bound}
yields
$
 A(9m,81)\leq6
$
for $3\nmid m$. 

Combining Theorem~\ref{thm:arith},
Proposition~\ref{prop:fc}, equation  \eqref{eq:alphabet},
and equation \eqref{eq:array-lower}, we obtain
\begin{equation}\label{eq:fullchain}
 p-1\leq F_c(P)\leq A(P,P^2)
 \leq A(mP,P^2)\leq P-1,
\end{equation}
where $P=p^s$ and $\gcd(m,p)=1$.
For $s=1$, we have 
$
 F_c(p)=A(p,p^2)=A(mp,p^2)=p-1.
$
It is natural to ask whether the 
condition $\gcd(p,m)=1$ in Theorem~\ref{thm:arith} can  be removed
for $s\geq2$. We propose the following conjecture.

\begin{conjecture}\label{conj:extra}
Let $p$ be a prime and $s\geq2$ an integer.
For every positive integer $m$ divisible by $p$,
\begin{equation}\label{eq:conjectured-bound}
 A(mp^s,p^{2s})\leq p^s-1.
\end{equation}
\end{conjecture}

The main difficulty in  extending the proof of
Theorem~\ref{thm:arith} to the case $p\mid m$ is
the loss of linear independence of the powers of
$\zeta_{P^2}$ appearing in \eqref{eq:column-expansion}
over the cyclotomic field generated by the phase
alphabet.
To see this, let $P=p^s$ and 
$q=mP=p^a m'$, where $a>s$ and $\gcd(m',p)=1$.
Let $K'=\Q(\zeta_q)$. By  the
cyclotomic degree formula \cite{washington},  we have 
\[
\begin{aligned}
 \left[K'(\zeta_{P^2}):K'\right]
 &=\frac{\varphi(\operatorname{lcm}(q,P^2))}
         {\varphi(q)}\\
 &=\frac{\varphi(p^{\max\{a,2s\}}m')}
         {\varphi(p^a m')}\\
 &=p^{\max\{2s-a,0\}}<P.
\end{aligned}
\]
It follows that, for every $\ell\in U$, the $P$
elements
\[
 1,\ \zeta_{P^2}^{\ell},\ \ldots,\
 \zeta_{P^2}^{\ell(P-1)}
\]
are linearly dependent over $K'$.
Consequently, the column Fourier coefficients
$S_{g,j}(\ell)$ can no longer be uniquely determined
from $\widehat g(\ell)$ by comparing coefficients
in \eqref{eq:column-expansion}.

Nevertheless, the conjectured upper bound holds
for all Sarwate-optimal families consisting of
sequences of the form \eqref{eq:columnfamily}
with $N=P$.
Indeed, Lemma~\ref{lem:columnfamily} and
Proposition~\ref{prop:fc} imply that any such family
contains at most $F_c(P)\leq P-1$ sequences.
Hence, any counterexample to
Conjecture~\ref{conj:extra} must contain at least
one sequence outside this class.

\section{Construction of Circular Florentine Arrays and
Sarwate-Optimal Sequence Families}
\label{sec:cyclic}

By Proposition~\ref{prop:fc}, 
$
 p-1\leq F_c(p^s)\leq p^s-1.
$
For $p=7$ and $s=2$, the bounds reported
by Song \cite[Table~1]{song2000} and
Ye et al.~\cite[Table~I]{ye2023} are
$
 6\leq F_c(7^2)\leq48.
$
In this section, we improve the lower bound on $F_c(7^2)$
from 6 to 7 by constructing a seven-row CFA of
order $7^2$.
% Our construction is based on the multiplicative action of
% a subgroup of $\Z_{p^2}^{\times}$ on $\Z_{p^2}$, which
% partitions the nonzero elements of $\Z_{p^2}$ into $p+1$
% orbits.
% By imposing a symmetry condition on the position maps,
% we reduce the construction of a $k$-row CFA of order $p^2$
% to finding a $k\times(p+1)$ matrix satisfying two orbit
% conditions.
% We then apply Lemma~\ref{thm:lift} to extend the resulting
% seven-row CFA of order $7^2$ to CFAs of order $7^{2t}$ for
% every positive integer $t$.

\subsection{An Orbit-Based Construction of Circular
Florentine Arrays}

Let $p$ be an odd prime.
By Lemma~\ref{lem:position}, constructing a $k$-row CFA
of order $p^2$ is equivalent to finding $k$ permutations
$\rho_0,\rho_1,\ldots,\rho_{k-1}$ of $\Z_{p^2}$ such that
$
 \rho_i-\rho_h
$
is also a permutation of $\Z_{p^2}$ for every $i\ne h$.
% The rows of the resulting CFA are given by
% $\pi_i=\rho_i^{-1}$, $0\leq i<k$.
Consider the multiplicative
subgroup
\begin{equation}\label{eq:subgroup-H}
 H_p=\{u^p:u\in\Z_{p^2}^{\times}\}
\end{equation}
of $\Z_{p^2}^{\times}$, where  $\Z_{p^2}^{\times}=\{x\in\Z_{p^2}:\gcd(x,p)=1\}$.
By the binomial theorem,
$
 (u+kp)^p\equiv u^p\pmod{p^2}
$
for every integer $k$.
Moreover, Fermat's little theorem gives 
$
 u^p\equiv u\pmod p.
$
It follows that $H_p$ contains exactly one representative
of each nonzero residue class modulo $p$ and 
$
 |H_p|=p-1.
$

For any $x\in\Z_{p^2}$, define its orbit under the
multiplicative action of $H_p$ by
\[
 H_px=\{cx:c\in H_p\}.
\]
If $c_1,c_2\in H_p$ are distinct, then
$c_1\not\equiv c_2\pmod p$, and hence
$c_1-c_2$ is a unit in $\Z_{p^2}$.
Consequently, for every nonzero $x\in\Z_{p^2}$,
$
 c_1x\not\equiv c_2x\pmod{p^2}.
$
Thus, every nonzero orbit has exactly $p-1$ elements.
The $p^2-1$ nonzero elements of $\Z_{p^2}$ are therefore
partitioned into
$
 \frac{p^2-1}{p-1}=p+1
$
pairwise disjoint orbits.

Let $R=\{r_1,r_2,\ldots,r_{p+1}\}$ be a complete set
of representatives of these nonzero orbits.
Then
\begin{equation}\label{eq:orbit-decomposition}
 \Z_{p^2}
 =\{0\}\cup H_pr_1\cup H_pr_2\cup\cdots\cup H_pr_{p+1},
\end{equation}
where the union is disjoint.
In particular, every nonzero $x\in\Z_{p^2}$ can be
uniquely written as
$
 x=cr_j,$ where $ 1\leq j\leq p+1$ and  $ c\in H_p$.   
Consider a  map $\rho:\Z_{p^2}\to\Z_{p^2}$ satisfying
\begin{equation}\label{eq:equivariant-map}
 \rho(0)=0,\qquad
 \rho(cx)=c\rho(x)
 \quad\text{for all }c\in H_p,\ x\in\Z_{p^2}.
\end{equation}
The following lemma provides a necessary and sufficient
condition for a map satisfying \eqref{eq:equivariant-map}
to be a permutation of $\Z_{p^2}$.

\begin{lemma}\label{lem:orbit-permutation}
Let $\rho:\Z_{p^2}\to\Z_{p^2}$ be a map satisfying
\eqref{eq:equivariant-map}.
Then $\rho$ is a permutation of $\Z_{p^2}$ if and only if
\[
 \rho(r_1),\rho(r_2),\ldots,\rho(r_{p+1})
\]
form a complete set of representatives of the nonzero
orbits of $H_p$.
\end{lemma}

\begin{proof}
For each $1\leq j\leq p+1$, by
\eqref{eq:equivariant-map}, we have
\begin{equation}\label{eq:orbit-image}
 \begin{aligned}
 \rho(H_pr_j)
 &=\{\rho(cr_j):c\in H_p\}\\
 &=\{c\rho(r_j):c\in H_p\}\\
 &=H_p\rho(r_j).
 \end{aligned}
\end{equation}
If $\rho(r_j)=0$, then every element of $H_pr_j$
is mapped to zero, and hence $\rho$ is not a permutation.
Otherwise, both $H_pr_j$ and $H_p\rho(r_j)$ contain
exactly $p-1$ elements.
It follows from \eqref{eq:orbit-image} that $\rho$
maps $H_pr_j$ bijectively onto $H_p\rho(r_j)$.

Since $\rho(0)=0$ and the nonzero elements of
$\Z_{p^2}$ are partitioned into $p+1$ orbits,
$\rho$ is a permutation of $\Z_{p^2}$ if and only if
\[
 H_p\rho(r_1),H_p\rho(r_2),\ldots,H_p\rho(r_{p+1})
\]
are pairwise distinct nonzero orbits.
This is equivalent to requiring that
$\rho(r_1),\rho(r_2),\ldots,\rho(r_{p+1})$
form a complete set of representatives of the
nonzero orbits of $H_p$.
\end{proof}

Note  that if two maps $\rho_i$ and $\rho_h$ satisfy
\eqref{eq:equivariant-map}, then 
\[
 \begin{aligned}
 (\rho_i-\rho_h)(cx)
 &=\rho_i(cx)-\rho_h(cx)\\
 &=c\rho_i(x)-c\rho_h(x)\\
 &=c(\rho_i-\rho_h)(x)
 \end{aligned}
\]
for every $c\in H_p$ and $x\in\Z_{p^2}$. Thus, 
$\rho_i-\rho_h$ also satisfies 
\eqref{eq:equivariant-map}. 
% Therefore, Lemma~\ref{lem:orbit-permutation} applies to
% both the individual maps and their pairwise differences.
% Combining this observation with
% Lemma~\ref{lem:position}, we obtain the following
% construction criterion for CFAs.

\begin{lemma}\label{lem:orbit-construction}
Let $T=(T_{i,j})$ be a $k\times(p+1)$ matrix over
$\Z_{p^2}$, where $0\leq i<k$ and $1\leq j\leq p+1$.
For each $0\leq i<k$, define a map
$\rho_i:\Z_{p^2}\to\Z_{p^2}$ by
\begin{equation}\label{eq:orbit-construction}
 \rho_i(0)=0,\qquad
 \rho_i(cr_j)=cT_{i,j},
 \quad c\in H_p,\quad 1\leq j\leq p+1.
\end{equation}
Then $\rho_0,\rho_1,\ldots,\rho_{k-1}$ are the
position maps of a $k$-row CFA of order $p^2$
if and only if the following two conditions hold.

\begin{enumerate}[label=\roman*),leftmargin=*]

\item For each $0\leq i<k$, the entries
\[
 T_{i,1},T_{i,2},\ldots,T_{i,p+1}
\]
form a complete set of representatives of the
nonzero orbits of $H_p$.

\item For any $0\leq i<h<k$, the differences
\[
 T_{i,1}-T_{h,1},\
 T_{i,2}-T_{h,2},\ \ldots,\
 T_{i,p+1}-T_{h,p+1}
\]
form a complete set of representatives of the
nonzero orbits of $H_p$.

\end{enumerate}
\end{lemma}

\begin{proof}
For any nonzero $x\in\Z_{p^2}$, write $x=cr_j$,
where $c\in H_p$ and $1\leq j\leq p+1$.
For every $a\in H_p$, we have
\[
 \rho_i(ax)=\rho_i(acr_j)
 =acT_{i,j}=a\rho_i(x),
\]
since $ac\in H_p$.
Thus, each $\rho_i$ satisfies
\eqref{eq:equivariant-map}, and so does each
difference $\rho_i-\rho_h$.

By \eqref{eq:orbit-construction}, we have
$
 \rho_i(r_j)=T_{i,j}
$
and
$
 (\rho_i-\rho_h)(r_j)=T_{i,j}-T_{h,j}.
$
It follows from Lemma~\ref{lem:orbit-permutation}
that condition i) is equivalent to each $\rho_i$
being a permutation of $\Z_{p^2}$, while condition ii)
is equivalent to each $\rho_i-\rho_h$, $i<h$,
being a permutation of $\Z_{p^2}$.
The desired result follows from
Lemma~\ref{lem:position}.
\end{proof}

Lemma~\ref{lem:orbit-construction} reduces the construction
of a $k$-row CFA of order $p^2$ with position maps
satisfying \eqref{eq:equivariant-map} to that of a
$k\times(p+1)$ matrix satisfying two orbit conditions.
In the following subsection, we apply this criterion
to the case $p=7$.

\subsection{A Seven-Row Circular Florentine Array
of Order 49}

Let $p=7$. In this case,  $
 H_7=\{1,18,19,30,31,48\}.
$
% Indeed, $5^7\equiv19\pmod{49}$ and
% \[
%  \begin{array}{c|rrrrrrr}
%  k&0&1&2&3&4&5&6\\ \hline
%  19^k\bmod49&1&19&18&48&30&31&1
%  \end{array}.
% \]
The 48 nonzero elements of $\Z_{49}$ are
partitioned into eight orbits, each containing 6
elements.
Let $
 R=\{r_1,r_2,\ldots,r_8\}=\{1,2,3,4,6,7,9,12\}
$ be a complete set of representatives of these nonzero orbits. 
The corresponding orbits are listed in
Table~\ref{tab:orbits49}.

\begin{table}[!htb]
\centering
\caption{The eight nonzero orbits of $H_7$ on $\Z_{49}$.}
\label{tab:orbits49}
\begin{tabular}{@{}ccl@{}}
\toprule
Orbit index $j$ & Representative $r_j$ & Orbit $H_7r_j$\\
\midrule
1 & 1  & $\{1,18,19,30,31,48\}$\\
2 & 2  & $\{2,11,13,36,38,47\}$\\
3 & 3  & $\{3,5,8,41,44,46\}$\\
4 & 4  & $\{4,22,23,26,27,45\}$\\
5 & 6  & $\{6,10,16,33,39,43\}$\\
6 & 7  & $\{7,14,21,28,35,42\}$\\
7 & 9  & $\{9,15,24,25,34,40\}$\\
8 & 12 & $\{12,17,20,29,32,37\}$\\
\bottomrule
\end{tabular}
\end{table}

By Lemma~\ref{lem:orbit-construction}, it suffices to
construct a $7\times8$ matrix over $\Z_{49}$ such that
each row and the  difference of any two
distinct rows form a complete set of representatives
of the eight nonzero orbits.
Consider the following matrix over $\Z_{49}$:
\begin{equation}\label{eq:seed-table}
 T=
 \begin{pmatrix}
 1&2&3&4&6&7&9&12\\
 19&38&8&27&16&35&24&32\\
 42&32&39&25&2&1&41&27\\
 16&18&34&8&26&14&11&17\\
 4&36&40&30&17&21&8&6\\
 38&48&37&40&39&42&27&8\\
 13&40&4&10&1&28&5&37
 \end{pmatrix}.
\end{equation}
The rows and columns of $T$ are indexed by
$0\leq i\leq6$ and $1\leq j\leq8$, respectively.
For each $0\leq i\leq6$, define
$\rho_i:\Z_{49}\to\Z_{49}$ by
\begin{equation}\label{eq:seven-maps}
 \rho_i(0)=0,\qquad
 \rho_i(cr_j)=cT_{i,j}\pmod{49},
 \quad c\in H_7,\quad 1\leq j\leq8.
\end{equation}
For example, since $8\equiv19\cdot3\pmod{49}$,
$r_3=3$, and $T_{2,3}=39$, we have
\[
 \rho_2(8)
 \equiv19T_{2,3}
 \equiv19\cdot39
 \equiv6\pmod{49}.
\]
Similarly, since $35\equiv19\cdot7\pmod{49}$,
$r_6=7$, and $T_{2,6}=1$, we have
\[
 \rho_2(35)
 \equiv19T_{2,6}
 \equiv19\cdot1
 \equiv19\pmod{49}.
\]

\begin{theorem}\label{thm:seven}
The seven maps $\rho_0,\rho_1,\ldots,\rho_6$ defined
in \eqref{eq:seven-maps} are permutations of $\Z_{49}$,
and their inverses
\[
 \pi_i=\rho_i^{-1},\qquad 0\leq i\leq6,
\]
form the rows of a CFA of order $49$.
Consequently, $ F_c(49)\ge 7.$
% \begin{equation}\label{eq:seven-seed}
%  7\leq F_c(7^2)\leq A(7^2,7^4)
%  \leq A(7^2m,7^4)\leq48
% \end{equation}
% for every positive integer $m$ with $\gcd(m,7)=1$.
\end{theorem}
\begin{proof}
By Lemma~\ref{lem:orbit-construction}, it suffices to verify
conditions i) and ii) for the matrix $T$ in
\eqref{eq:seed-table}.
Define the orbit index map
$\nu:\Z_{49}\to\{0,1,\ldots,8\}$ by
\[
 \nu(x)=
 \begin{cases}
 0,&x=0,\\
 j,&x\in H_7r_j,\quad 1\leq j\leq8.
 \end{cases}
\]
For any vector $\mathbf a=(a_1,\ldots,a_8)$ over $\Z_{49}$,
define
\[
 \nu(\mathbf a)
 =\bigl(\nu(a_1),\ldots,\nu(a_8)\bigr).
\]
Then the entries of $\mathbf a$ form a complete set of
representatives of the eight nonzero orbits if and only if
$\nu(\mathbf a)$ is a permutation of $(1,2,\ldots,8)$.

Let $\mathbf T_i$ denote the $i$th row of $T$.
We therefore need to verify that each of the following
$7+\binom{7}{2}=28$ vectors is a permutation of
$(1,2,\ldots,8)$:
\[
 \nu(\mathbf T_i),\qquad 0\leq i\leq6,
\]
and
\[
 \nu(\mathbf T_i-\mathbf T_h),
 \qquad 0\leq i<h\leq6.
\]
For example, consider 
$
 \mathbf T_1=(19,38,8,27,16,35,24,32)$ and $
 \mathbf T_3=(16,18,34,8,26,14,11,17).
$
Note that 
$
 \mathbf T_1-\mathbf T_3\pmod{49}
 =(3,20,23,19,39,21,13,15).
$
By Table~\ref{tab:orbits49}, we obtain
\[
 \nu(\mathbf T_1-\mathbf T_3)
 =(3,8,4,1,5,6,2,7),
\]
which is a permutation of $(1,2,\ldots,8)$.

The remaining vectors can be verified in the same manner.
For completeness, all $28$ vectors are listed in
Table~\ref{tab:orbit-checks}, where each vector is
represented by a string of eight digits.
For example, the vector $(3,8,4,1,5,6,2,7)$ is denoted
by \texttt{38415627}.

\begin{table}[!htb]
\centering
\caption{Orbit indices of the rows of $T$ and their
pairwise differences. The entry in row $i$ and column
$h$ $(i<h)$ represents $\nu(\mathbf T_i-\mathbf T_h)$.}
\label{tab:orbit-checks}
\small
\setlength{\tabcolsep}{4pt}
\begin{tabular}{@{}cc|cccccc@{}}
\toprule
$i$ & $\nu(\mathbf T_i)$
 & $h=1$ & $h=2$ & $h=3$
 & $h=4$ & $h=5$ & $h=6$\\
\midrule
$0$ & \texttt{12345678}
 & \texttt{12345678}
 & \texttt{31264587}
 & \texttt{75148623}
 & \texttt{37842615}
 & \texttt{83725614}
 & \texttt{82153647}\\
$1$ & \texttt{12345678}
 & --
 & \texttt{45126783}
 & \texttt{38415627}
 & \texttt{72831654}
 & \texttt{15824637}
 & \texttt{52487613}\\
$2$ & \texttt{68572134}
 & -- & --
 & \texttt{46387215}
 & \texttt{24137856}
 & \texttt{45278361}
 & \texttt{83671425}\\
$3$ & \texttt{51734628}
 & -- & -- & --
 & \texttt{81547632}
 & \texttt{41382657}
 & \texttt{34127658}\\
$4$ & \texttt{42718635}
 & -- & -- & -- & --
 & \texttt{78354612}
 & \texttt{74285631}\\
$5$ & \texttt{21875643}
 & -- & -- & -- & -- & --
 & \texttt{73512648}\\
$6$ & \texttt{27451638}
 & -- & -- & -- & -- & -- & --\\
\bottomrule
\end{tabular}
\end{table}

As a consequence,   both conditions in
Lemma~\ref{lem:orbit-construction} are satisfied.
It follows that $\rho_0,\rho_1,\ldots,\rho_6$ are the
position maps of a seven-row CFA of order $49$.
Hence,
$
 F_c(49)\geq7.
$
\end{proof}

We now construct a Sarwate-optimal family of perfect
sequences from the seven-row CFA obtained in
Theorem~\ref{thm:seven}.
% Recall that $\rho_i(x)$ denotes the position of the
% symbol $x$ in row $i$.
% Thus, the symbol in position $j$ of row $i$ is
% $\pi_i(j)=\rho_i^{-1}(j)$.
Taking $N=49$ and $u_{i,j}=1$ in
Lemma~\ref{lem:columnfamily}, we obtain seven
$49$-phase sequences $g_0,g_1,\ldots,g_6$ of length
$7^4$ given by
\begin{equation}\label{eq:seven-sequences}
 g_i(j+49t)=\zeta_{49}^{\,t\rho_i^{-1}(j)},
 \qquad 0\leq j,t<49,\quad 0\leq i\leq6.
\end{equation}
By Lemma~\ref{lem:columnfamily}, each $g_i$ is perfect,
and for any $0\leq i<h\leq6$ and $\tau\in\Z_{7^4}$, 
$
 |C_{g_i,g_h}(\tau)|=49.
$
% Hence, these seven sequences form a Sarwate-optimal
% family.

\subsection{Extension to Higher Orders}

The seven-row CFA of order $49$ constructed above can
be extended to a seven-row CFA of order $49^t$ for every
positive integer $t$ by applying
Lemma~\ref{thm:lift}.
This yields an infinite family of CFAs and corresponding
Sarwate-optimal families of perfect polyphase sequences.

\begin{corollary}\label{cor:seven-even}
For every positive integer $t$,
$
 F_c(7^{2t})\geq7.
$
Moreover, for every positive integer $m$ with
$\gcd(m,7)=1$, we have
\begin{equation}\label{eq:seven-even}
 7\leq F_c(7^{2t})
 \leq A(7^{2t},7^{4t})
 \leq A(m7^{2t},7^{4t})
 \leq7^{2t}-1.
\end{equation}
\end{corollary}

% \begin{proof}
% By Lemma~\ref{thm:lift} and Theorem~\ref{thm:seven},
% we have
% \[
%  F_c(7^{2t})=F_c(49^t)\geq F_c(49)\geq7.
% \]
% For completeness, we give an explicit description of
% the resulting position maps.

% Let $N=49^t$. Every integer $0\leq x<N$ has a unique
% base-$49$ expansion
% \[
%  x=\sum_{k=0}^{t-1}x_k49^k,
%  \qquad 0\leq x_k<49.
% \]
% For each $0\leq i\leq6$, define
% $R_i:\Z_N\to\Z_N$ by
% \begin{equation}\label{eq:lifted-maps}
%  R_i(x)=\sum_{k=0}^{t-1}\rho_i(x_k)49^k,
% \end{equation}
% where $\rho_i$ is defined in \eqref{eq:seven-maps}.
% Repeated application of Lemma~\ref{thm:lift} shows
% that $R_0,R_1,\ldots,R_6$ are the position maps of
% a seven-row CFA of order $N$.

% Applying Lemma~\ref{lem:columnfamily}, we obtain seven
% $N$-phase perfect sequences of length $N^2$ given by
% \begin{equation}\label{eq:lifted-sequences}
%  g_i^{(t)}(j+Nu)=\zeta_N^{\,uR_i^{-1}(j)},
%  \qquad 0\leq j,u<N,\quad 0\leq i\leq6.
% \end{equation}
% These sequences satisfy
% \[
%  \left|C_{g_i^{(t)},g_h^{(t)}}(\tau)\right|=N
% \]
% for every $i\ne h$ and every $\tau\in\Z_{N^2}$.
% Therefore, by \eqref{eq:alphabet} and
% \eqref{eq:array-lower},
% \[
%  7\leq F_c(N)\leq A(N,N^2)\leq A(mN,N^2)
% \]
% for every positive integer $m$.
% If $\gcd(m,7)=1$, Theorem~\ref{thm:arith} further gives
% \[
%  A(mN,N^2)\leq N-1.
% \]
% Substituting $N=7^{2t}$ completes the proof.
% \end{proof}

For every prime $p$, Proposition~\ref{prop:fc} gives
$F_c(p)=p-1$ and $F_c(p^2)\geq p-1$.
It is therefore natural to ask whether the latter
inequality can be strengthened to $F_c(p^2)\geq p$
for odd primes $p$.
For $p=3$, it is known that $F_c(9)=2$
\cite{zhang2023orthomorphisms}.  Song \cite{song2000} constructed a
four-row CFA of order $27$, showing that
$F_c(3^3)\geq4$.
For $p=5$, Kirtchakov \cite{kirtchakov} constructed
a five-row CFA of order $25$, establishing
$F_c(5^2)\geq5$.
Together with our construction of a seven-row CFA
of order $49$ in Theorem~\ref{thm:seven}, these results
suggest the following conjecture. 

\begin{conjecture}\label{conj:beyond}
For every prime $p\geq5$,
$
 F_c(p^2)\geq p.
$
\end{conjecture}

\section{Conclusion}\label{sec:conclusion}

In this paper, we investigated the maximum size of
Sarwate-optimal families of unimodular perfect sequences.
By exploiting the connection between perfect sequences
and mutually unbiased bases, we improved the general
upper bound on $A(L)$ from $L$ to $L-1$.
This bound is tight for every prime length, whereas
$A(4)=A(6)=1$ shows that it can be strict for
composite lengths.

For perfect polyphase sequences of length $p^{2s}$,
we established the sharper upper bound
$A(mp^s,p^{2s})\leq p^s-1$ under the condition
$\gcd(m,p)=1$.
By combining cyclotomic field descent with Fourier
analysis, we showed that the column position maps
associated with the sequences in a Sarwate-optimal
family, as well as their pairwise differences,
are injective on $\Z_{p^s}^{\times}$ for $p^s>2$.
We conjecture that the same upper bound also holds when $\gcd(m,p)=p$.

In addition, we developed an orbit-based
criterion for constructing CFAs of prime-square order.
Using this criterion, we constructed a seven-row CFA
of order $49$, improving the previously reported lower
bound on $F_c(49)$ from 6 to 7.
% By applying the lifting construction, we further
% obtained
% $
%  7\leq F_c(7^{2t})\leq A(7^{2t},7^{4t})
% $
% for every positive integer $t$.
% Motivated by the constructions of orders $25$ and $49$,
Finally, 
we conjecture that $F_c(p^2)\geq p$ for every prime
$p\geq5$.
It would also be of interest to determine whether
$A(p^s,p^{2s})=F_c(p^s)$ holds for all odd primes
$p$ and positive integers $s\ge 2$.

\end{document}